\documentclass[11pt]{article}
\usepackage[T1]{fontenc}
\usepackage[margin=1in]{geometry}
\usepackage{graphicx}
\usepackage{booktabs}
\usepackage{tabularx}
\usepackage{microtype}
\usepackage{xcolor}
\usepackage{float}
\usepackage[colorlinks=true,linkcolor=black,citecolor=blue,urlcolor=blue!45!black]{hyperref}
\usepackage{etoolbox,orcidlink}
\usepackage[font=small,labelfont=bf]{caption}
\usepackage{placeins}
\title{A Dataset Catalog for Scientific Visualization}

\newcommand{\authorwithorcid}[2][]{#2\ifblank{#1}{}{\,\orcidlink{#1}}}

\author{
  \authorwithorcid[0000-0001-6554-2327]{Huyen N. Nguyen},
  \authorwithorcid[0000-0003-2192-3843]{Pascal Grosset}, 
  \authorwithorcid[0000-0001-6244-9696]{Li-Ta Lo},
  \authorwithorcid[0000-0002-5479-3726]{Roxana Bujack} \\[1ex]
  CAI-3, Los Alamos National Laboratory, Los Alamos, NM, USA \\[1ex]
  \texttt{\{huyen, pascalgrosset, ollie, bujack\}@lanl.gov}}

\date{}

\begin{document}

\maketitle
\begin{abstract}
Scientific visualization (SciVis) relies on scientific data. Finding suitable datasets, however, is challenging because they are distributed across institutions and servers. To address this challenge, we developed a centralized catalog that contains references to scientific datasets to support their discovery and reuse. The current prototype contains 103 entries from seven collections, with descriptions, source links, and information about data formats, scope, and estimated download sizes. We developed this prototype as both a working resource and a basis for gathering feedback from the SciVis community. This paper describes the motivation, current functionality, and next steps toward a sustainable, community-driven catalog. We plan and look forward to involving community members in refining and extending the catalog into a shared, community-driven resource that will better serve researchers, practitioners, educators, and students.
\end{abstract}

\section{Motivation}
Scientific visualization helps subject matter experts gain insight from their data~\cite{hansen2005visualization}. For visualization researchers, it is fundamentally important to understand the science behind the data~\cite{johnson2004problems}. This helps them, for example, to design and test visual metaphors and algorithms that can be applied to real world datasets in a useful and meaningful way. However, scientific datasets and their associated visualizations are often distributed across repositories, project websites, and personal storage systems, with inconsistent formats and metadata. This fragmentation makes discovery and reuse difficult, where valuable resources may be overlooked, and essential information about their provenance, scientific context, and prior uses may be difficult to recover. 

Finding and exploring a dataset also requires understanding what is available and whether it is suitable for a particular task and audience. Research on data sharing emphasizes that data can be difficult to interpret outside the context in which they were created~\cite{borgman2012conundrum}. A researcher may need a time-dependent simulation to study flow, an educator may want a small volume for a classroom exercise, and a student may be looking for an example that works with a familiar visualization tool. Such metadata needed to inform these choices is often spread across a project description, a download page, and individual file listings. For example, a size label may vary in meaning, as it could describe a single field, a compressed archive, a complete time series, or the capacity of a remote database. Without that context, comparing datasets and planning their use can be difficult.

These concerns connect to the FAIR guiding principles, which aim to make data and metadata \textit{Findable}, \textit{Accessible}, \textit{Interoperable}, and \textit{Reusable}~\cite{wilkinson2016fair}. In particular, searchable metadata and descriptions of provenance help users discover and assess resources for reuse. Community efforts such as FAIRsharing illustrate the role of curated descriptions and links in helping users navigate standards, repositories, and data policies~\cite{sansone2019fairsharing}.

We therefore created the SciVis catalog to provide a common starting point for exploring existing collections, with reference links to the original resources and their documentation. Dataset files remain with their publishers, and users should cite the original datasets and credit their creators, consistent with the Joint Principles for Data Citation~\cite{altman2015introduction}. Our prototype supports the discovery and reuse goals of FAIR by providing metadata that helps users assess the scientific context of a dataset, its format, scope, and estimated download requirements.

\paragraph{Existing collections and platforms.} The National Data Platform~\cite{ndp_catalog} helps users discover data across disciplines, and the Registry of Open Data on AWS~\cite{aws_open_data} lists datasets available through AWS, including an OME-Zarr version of the Open SciVis collection. Open SciVis~\cite{klacansky2017openscivis} provides scalar volumes with information about their dimensions and data types.  SDRBench~\cite{sdrbench_website,zhao2020sdrbench} provides reference datasets, tools, and error metrics for evaluating lossy compression.

Our catalog complements these resources by providing a central reference for finding and comparing datasets across SciVis collections. For example, a researcher planning a weather visualization can compare a single Hurricane Isabel snapshot from SDRBench (about 1.25~GB) with the full four-hour HD(CP)$^2$ simulation series from the SciVis contests (about 2.70~TB)~\cite{scivis2017_hdcp2}. Seeing the temporal coverage, file format, and estimated download size together helps the researcher judge which dataset fits the analysis and the computing resources available.

\section{The Catalog Prototype}

\begin{figure}[H]
  \centering
  \includegraphics[width=.99\textwidth]{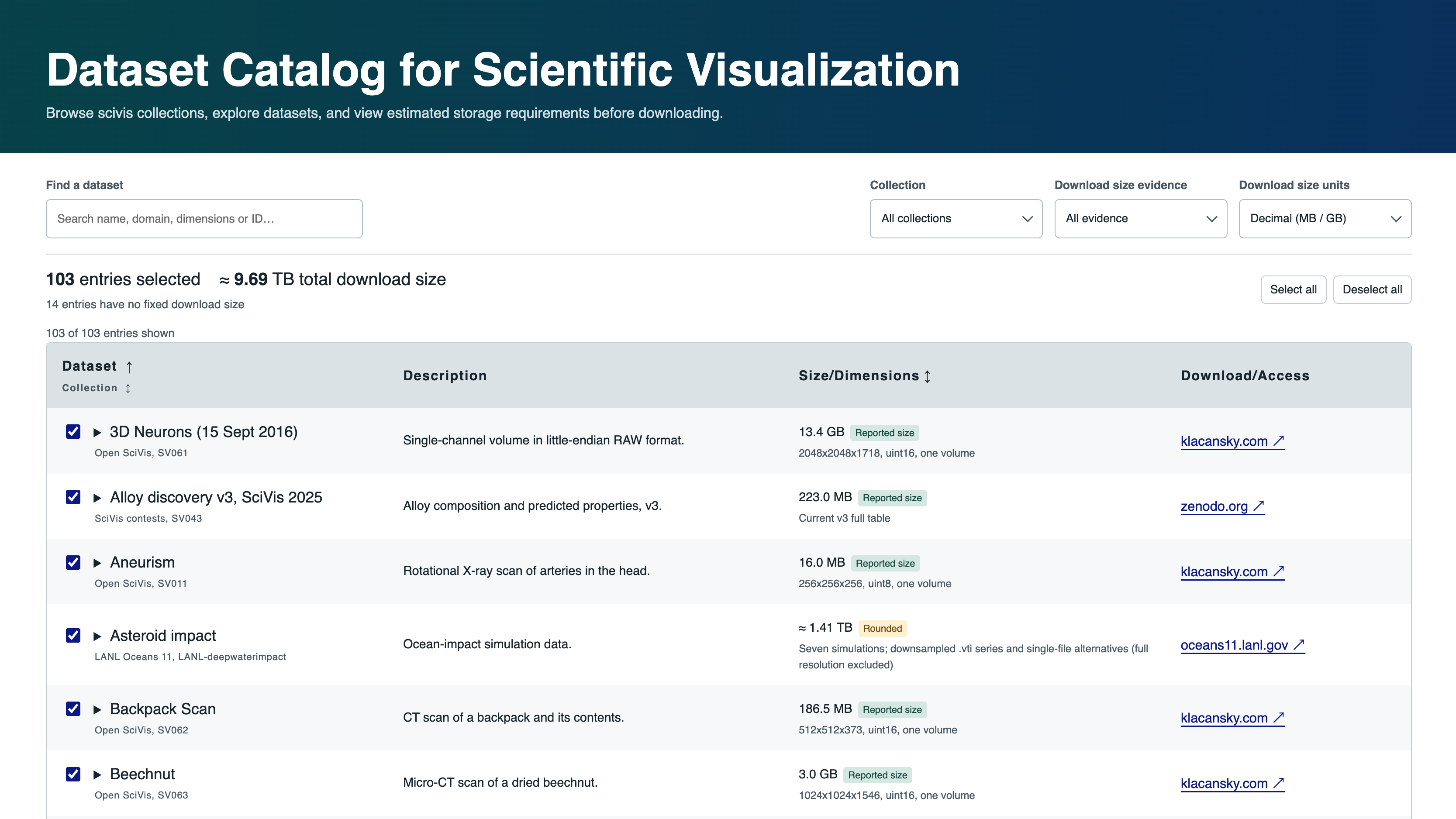}
  \caption{Overview of the SciVis dataset catalog. Users can search for datasets, filter by collection and download-size evidence, inspect individual entries, and compare estimated download requirements.
  }
  \label{fig:overview}
\end{figure}

Figure~\ref{fig:overview} shows the main interface of the catalog, available at \url{https://huyen-nguyen.github.io/scivis-catalog/}. The catalog presents datasets in a searchable table and allows users to select entries, inspect metadata, and view estimated download requirements before following source links.  

\subsection{Collecting Datasets}

The initial collection brings together resources from Open SciVis~\cite{klacansky2017openscivis}, SDRBench~\cite{sdrbench_website,zhao2020sdrbench}, Los Alamos National Laboratory (LANL) Oceans~11~\cite{lanl_oceans11}, the SciVis contests~\cite{ieee_scivis_contests}, the Johns Hopkins Turbulence Database (JHTDB)~\cite{jhtdb, li2008turbulence}, Voreen~\cite{voreen_datasets}, and Stanford volume data archive~\cite{stanford_volume_archive}. Table~\ref{tab:collections} summarizes their representation in the prototype. These sources cover a range of scientific contexts, including medical imaging, fluid dynamics, weather and climate, cosmology, combustion, fusion, and manufacturing. The available data includes 2D and 3D scalar-, vector-, and tensor-valued data stored on structured as well as unstructured meshes. Some are time-dependent and some are ensembles.

\begin{table}%
  \centering
  \small
  \renewcommand{\arraystretch}{1.12}
  \caption{Collections represented in the current catalog. Counts refer to catalog entries where one entry may describe a single volume or a selected simulation package. }
  \label{tab:collections}
  \begin{tabularx}{\textwidth}{@{}l r X@{}}
    \toprule
    Collection & Entries & Examples of included resources \\
    \midrule
    \href{http://klacansky.com/open-scivis-datasets/}{Open SciVis~\cite{klacansky2017openscivis}} & 55 & RAW scalar volumes with dimensions and data types \\
    \href{https://sdrbench.github.io/datasets.html}{SDRBench~\cite{sdrbench_website,zhao2020sdrbench}} & 12 & Climate, cosmology, combustion, and other simulation packages \\
    \href{https://oceans11.lanl.gov/}{LANL Oceans 11~\cite{lanl_oceans11}} & 11 & Wildfire, fusion, shock, and manufacturing collections \\
    SciVis contests~\cite{ieee_scivis_contests} & 10 & Weather, ocean, brain-network, and alloy datasets \\
    \href{https://turbulence.idies.jhu.edu/home}{JHTDB~\cite{jhtdb, li2008turbulence}} & 9 & Turbulence databases accessed through remote services \\
    \href{https://www.uni-muenster.de/Voreen/download/workspaces_and_data_sets.html}{Voreen~\cite{voreen_datasets}} & 3 & PET, CT, and other example volumes \\
    \href{https://graphics.stanford.edu/data/voldata/}{Stanford Volume Data~\cite{stanford_volume_archive}} & 3 & CT and MRI volume data \\
    \midrule
    Total & 103 & \\
    \bottomrule
  \end{tabularx}
\end{table}

The LANL Oceans~11 collections illustrate the variety of resources and metadata that must be brought together. They include Cloverleaf hydrodynamics~\cite{lanl-cloverleaf}, Gray-Scott reaction diffusion~\cite{lanl-gray-scott}, Poisson electrostatics~\cite{lanl-electrostatics}, heat equations~\cite{lanl-heat-equations}, HEAT shock simulations~\cite{lanl-heat}, Bowtie manufacturing data~\cite{lanl-bowtie-rounds-1-2, lanl-bowtie-round-3}, Monopoly steel X-ray computed tomography~\cite{lanl-monopoly}, FireTec wildfire simulations~\cite{banesh_firetec}, asteroid impact simulations~\cite{lanl-asteroid-impact}, and NIF fusion outputs~\cite{lanl-nif}. Some are distributed as a single archive; others contain many files organized by simulation, time step, or resolution. The FireTec entry, for example, lists 527 VTK StructuredGrid files across seven simulations, while the NIF entry lists 20 HDF5/FLASH plot files. 

Because the same data may be packaged in more than one way, the catalog records both the scientific resource and the particular representation available for use. For example, the HD(CP)$^2$ weather simulation~\cite{scivis2017_hdcp2} has one entry with two download options: a full four-hour series and a smaller single-time-step subset. Only the selected option contributes to the estimated download total. Similarly, several LANL datasets are available both as archives and as expanded files; the catalog lists the two representations separately so that the same data are not counted twice.

\subsection{Functionality and Features}

\begin{figure}%
  \centering
  \includegraphics[width=\textwidth]{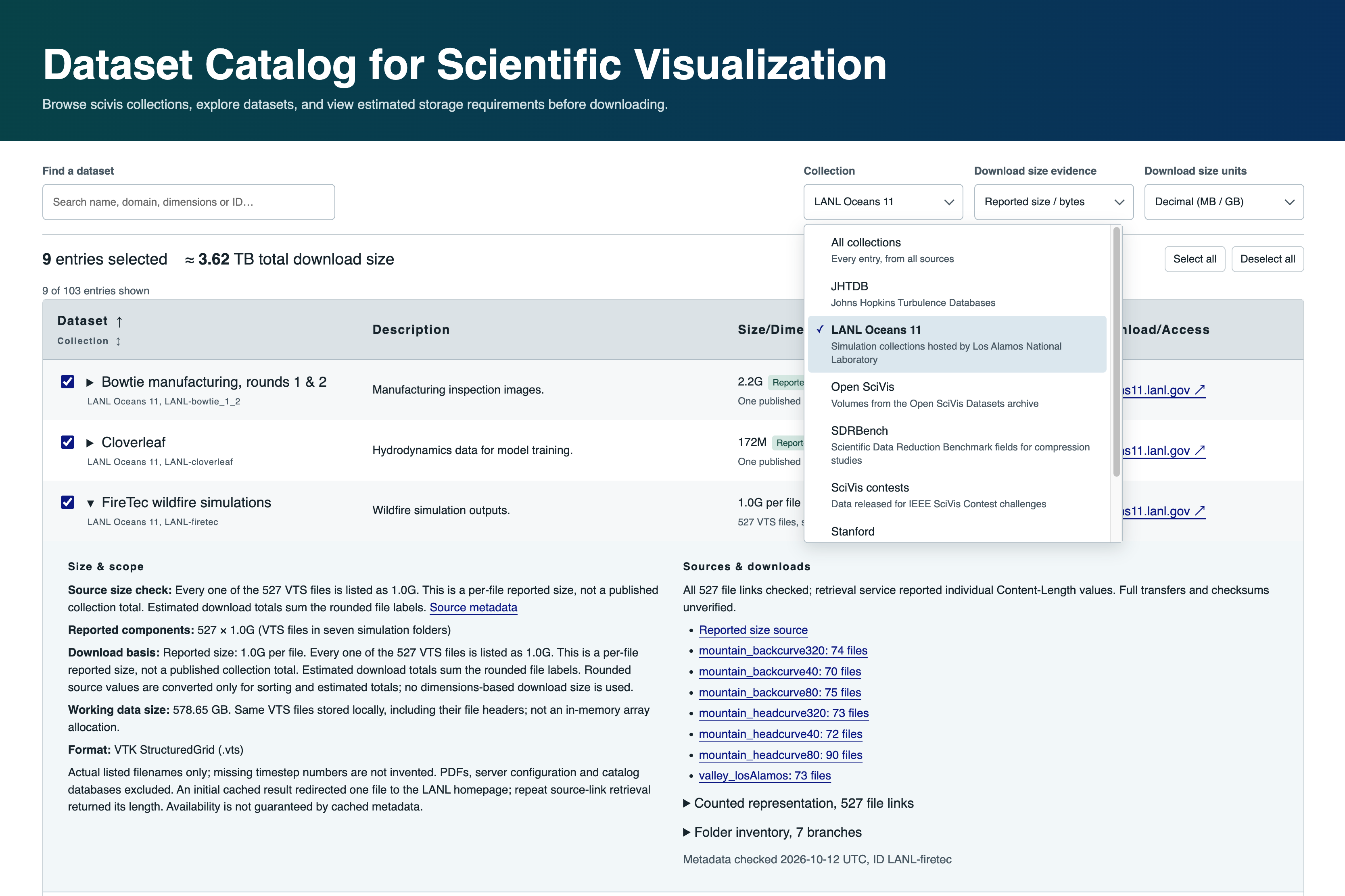}
  \caption{The LANL Oceans~11 collection with the FireTec wildfire entry expanded. Nine entries match the reported-size filter shown here; the catalog contains 11 LANL entries in total.}
  \label{fig:lanl}
\end{figure}

The catalog presents each entry in a table with four columns: \emph{Dataset}, \emph{Description}, \emph{Size/Dimensions}, and \emph{Download/Access}. Each row gives the dataset name, collection, and identifier, followed by a short description and the available size information. The scope may describe a single volume, a set of fields or time steps, or a collection of files. Access links lead to downloads, publisher pages, file listings, registration pages, or remote services. Figure~\ref{fig:lanl} shows an expanded entry for the FireTec wildfire simulations~\cite{banesh_firetec}. The interface supports

\begin{itemize}
  \item \textbf{Checkboxes} allow users to select datasets and see their combined estimated download size. \textit{Select all} and \textit{Deselect all} apply to the visible rows.

  \item \textbf{Filtering} narrows the table by collection or the evidence available for download sizes. Changing a setting in the dropdowns \emph{Collection}, \emph{Download size evidence}, or \emph{Download size units} menu replaces the previous selection with all entries shown under the current filters. 

  \item \textbf{Searching} by name, identifier, scientific domain, or descriptive information, including dimensions. The table shows only matching datasets, and previously selected datasets remain selected even when they no longer appear in the results. Entries can also be sorted by name, collection, or download size.

  \item \textbf{Expanding} a row shows its format, scope, working data size, sources, and download links, along with an explanation of the size estimate. Some entries also include component sizes, file inventories, related representations, detached nearly raw raster data (NRRD) headers describing how to read the multidimensional array data that follow, and link-check results.
\end{itemize}

\paragraph{Understanding sizes and scope.}
The catalog keeps the original size descriptors from each source and explains how they are used in the totals. The numbers these labels denote may be rounded. For example, the FireTec listing gives 1.0G for each of its 527 files. Interpreting the listing units as binary gives an estimated total of 527~GiB. Users can display totals in decimal or binary units. With the full HD(CP)$^2$ series selected, the default selection of 87 entries totals approximately 8.28~TB, or 7.53~TiB. All 87 sizes come from rounded source values. 

Remote database capacities, such as those reported by JHTDB, are excluded from download totals because the quantity of data retrieved depends on the subset requested. Working data sizes are listed separately and may describe a calculated scalar payload, stored files, or an estimate of unpacked size. Additional disk space and memory may therefore be needed to process the data.

\paragraph{Access, contribution, and reuse.}

The prototype uses HTML and JavaScript to display metadata stored in a JSON catalog. The JSON file also makes the metadata available for use outside the browser interface. Community members can suggest a new entry or correction through a 
\href{https://github.com/huyen-nguyen/scivis-catalog/issues/new}{GitHub issue\footnote{\url{https://github.com/huyen-nguyen/scivis-catalog/issues/new}}} or edit the JSON catalog and submit a \href{https://github.com/huyen-nguyen/scivis-catalog/pulls}{pull request\footnote{\url{https://github.com/huyen-nguyen/scivis-catalog/pulls}}}.

\section{Conclusion and Future Work}

The challenge of finding appropriate datasets motivated us to create this catalog, a centralized resource for discovering scientific datasets distributed across the web. This paper describes the motivation for the catalog, its scope, and the current functionality of the prototype. Our long-term goal is to develop a community-driven and sustainable catalog. To that end, we invite anyone interested in improving access to SciVis resources and supporting their reuse to contribute. Community members who would like to continue the conversation or participate in the catalog development can contact \href{mailto:huyen@lanl.gov}{\texttt{huyen@lanl.gov}}. Through continued collaboration, we hope the catalog will serve the evolving needs of the scientific visualization community.

\section*{Acknowledgements}
We thank Kei Davis for his help. This work is released under LANL LA-UR-26-30352 and was supported by the National Nuclear Security Administration (NNSA) Advanced Simulation and Computing (ASC) Program under grant number DE-SCL0000089.

\bibliographystyle{abbrv}
\bibliography{references}

@book{hansen2005visualization,
  editor    = {Hansen, Charles D. and Johnson, Chris R.},
  title     = {The Visualization Handbook},
  publisher = {Elsevier Academic Press},
  year      = {2005},
  isbn      = {978-0-12-387582-2},
  note      = {\url{https://www.sciencedirect.com/science/book/9780123875822}}
}

@article{johnson2004problems,
  author  = {Johnson, Chris},
  title   = {Top Scientific Visualization Research Problems},
  journal = {IEEE Computer Graphics and Applications},
  year    = {2004},
  volume  = {24},
  number  = {4},
  pages   = {13--17},
  note    = {DOI: \url{https://doi.org/10.1109/MCG.2004.20}}
}

@article{borgman2012conundrum,
  author  = {Borgman, Christine L.},
  title   = {The Conundrum of Sharing Research Data},
  journal = {Journal of the American Society for Information Science and Technology},
  year    = {2012},
  volume  = {63},
  number  = {6},
  pages   = {1059--1078},
  note    = {DOI: \url{https://doi.org/10.1002/asi.22634}}
}

@misc{scivis2017_hdcp2,
  author       = {{German Climate Computing Center (Deutsches Klimarechenzentrum, DKRZ)}},
  title        = {{HD(CP)}\textsuperscript{2}: High-Definition Clouds and Precipitation to Advance Climate Prediction},
  year         = {2017},
  howpublished = {\url{https://scivis2017.dkrz.de/hd-cp-2.html}},
  url          = {https://scivis2017.dkrz.de/hd-cp-2.html},
  note         = {Accessed: 2026-12-08}
}

@article{wilkinson2016fair,
  author  = {Wilkinson, Mark D. and
             Dumontier, Michel and
             Aalbersberg, IJsbrand Jan and
             Appleton, Gabrielle and
             Axton, Myles and
             Baak, Arie and
             Blomberg, Niklas and
             Boiten, Jan-Willem and
             da Silva Santos, Luiz Bonino and
             Bourne, Philip E. and
             Bouwman, Jildau and
             Brookes, Anthony J. and
             Clark, Tim and
             Crosas, Merc{\`e} and
             Dillo, Ingrid and
             Dumon, Olivier and
             Edmunds, Scott and
             Evelo, Chris T. and
             Finkers, Richard and
             Gonzalez-Beltran, Alejandra and
             Gray, Alasdair J. G. and
             Groth, Paul and
             Goble, Carole and
             Grethe, Jeffrey S. and
             Heringa, Jaap and
             Hooft, Rob and
             Kuhn, Tobias and
             Kok, Ruben and
             Kok, Joost and
             Lusher, Scott J. and
             Martone, Maryann E. and
             Mons, Albert and
             Packer, Abel L. and
             Persson, Bengt and
             Rocca-Serra, Philippe and
             Roos, Marco and
             van Schaik, Rene and
             Sansone, Susanna-Assunta and
             Schultes, Erik and
             Sengstag, Thierry and
             Slater, Ted and
             Strawn, George and
             Swertz, Morris A. and
             Thompson, Mark and
             van der Lei, Johan and
             van Mulligen, Erik and
             Velterop, Jan and
             Waagmeester, Andra and
             Wittenburg, Peter and
             Wolstencroft, Katherine and
             Zhao, Jun and
             Mons, Barend},
  title   = {{The {FAIR} Guiding Principles for Scientific Data Management and Stewardship}},
  journal = {Scientific Data},
  volume  = {3},
  number  = {1},
  pages   = {160018},
  publisher = {Nature Publishing Group},
  year    = {2016},
  note    = {DOI: \url{https://doi.org/10.1038/sdata.2016.18}}
}

@article{sansone2019fairsharing,
  author  = {Sansone, Susanna-Assunta and
             McQuilton, Peter and
             Rocca-Serra, Philippe and
             Gonzalez-Beltran, Alejandra and
             Izzo, Massimiliano and
             Lister, Allyson L. and
             Thurston, Milo and
             {the FAIRsharing Community}},
  title   = {{FAIRsharing} as a Community Approach to Standards, Repositories and Policies},
  journal = {Nature Biotechnology},
  year    = {2019},
  volume  = {37},
  number  = {4},
  pages   = {358--367},
  note    = {DOI: \url{https://doi.org/10.1038/s41587-019-0080-8}}
}

@article{altman2015introduction,
  title     = {An introduction to the joint principles for data citation},
  author    = {Altman, Micah and Borgman, Christine and Crosas, Merc{\`e} and Matone, Maryann},
  journal   = {Bulletin of the Association for Information Science and Technology},
  volume    = {41},
  number    = {3},
  pages     = {43--45},
  year      = {2015},
  publisher = {Wiley Online Library}
}

@misc{klacansky2017openscivis,
  author       = {Pavol Klacansky},
  title        = {Open SciVis Datasets},
  year         = {2017},
  month        = dec,
  howpublished = {\url{http://klacansky.com/open-scivis-datasets/}},
  url          = {http://klacansky.com/open-scivis-datasets/},
  note         = {Accessed November 20, 2026}
}

@misc{ndp_catalog,
  author       = {{National Data Platform}},
  title        = {{NDP} Catalog},
  howpublished = {\url{https://nationaldataplatform.org/documentation/ndp-catalog/}},
  url          = {https://nationaldataplatform.org/documentation/ndp-catalog/},
  note         = {Accessed December 8, 2026}
}

@misc{aws_open_data,
  author       = {{Amazon Web Services}},
  title        = {{OME-Zarr Open SciVis Datasets}},
  howpublished = {\url{https://registry.opendata.aws/ome-zarr-open-scivis/}},
  url          = {https://registry.opendata.aws/ome-zarr-open-scivis/},
  note         = {Accessed December 8, 2026}
}

@misc{sdrbench_website,
  author       = {{SDRBench}},
  title        = {{Scientific Data Reduction Benchmarks}},
  howpublished = {\url{https://sdrbench.github.io/}},
  url          = {https://sdrbench.github.io/},
  note         = {Accessed November 20, 2026}
}

@inproceedings{zhao2020sdrbench,
  author    = {Kai Zhao and Sheng Di and Xin Liang and Sihuan Li and
               Dingwen Tao and Julie Bessac and Zizhong Chen and Franck Cappello},
  title     = {{SDRBench}: Scientific Data Reduction Benchmark for Lossy Compressors},
  booktitle = {2020 IEEE International Conference on Big Data (Big Data)},
  pages     = {2716--2724},
  year      = {2020},
  note      = {DOI: \url{https://doi.org/10.1109/BigData50022.2020.9378449}}
}

@misc{ieee_scivis_contests,
  author       = {{IEEE SciVis Contest}},
  title        = {IEEE SciVis Contests},
  howpublished = {\url{https://sciviscontest2026.github.io/pastcontests/}},
  url          = {https://sciviscontest2026.github.io/pastcontests/},
  note         = {Accessed November 20, 2026}
}

@misc{jhtdb,
  author       = {{Johns Hopkins University}},
  title        = {{Johns Hopkins Turbulence Database (JHTDB)}},
  howpublished = {\url{https://turbulence.idies.jhu.edu/home}},
  url          = {https://turbulence.idies.jhu.edu/home},
  note         = {Accessed November 20, 2026}
}

@article{li2008turbulence,
  author  = {Yi Li and Eric Perlman and Minping Wan and Yunke Yang and
             Charles Meneveau and Randal Burns and Shiyi Chen and
             Alexander Szalay and Gregory Eyink},
  title   = {A Public Turbulence Database Cluster and Applications to
             Study Lagrangian Evolution of Velocity Increments in Turbulence},
  journal = {Journal of Turbulence},
  volume  = {9},
  pages   = {N31},
  year    = {2008},
  note    = {DOI: \url{https://doi.org/10.1080/14685240802376389}}
}

@misc{voreen_datasets,
  author       = {{University of M{\"u}nster}},
  title        = {{Voreen}: Workspaces and Data Sets},
  howpublished = {\url{https://www.uni-muenster.de/Voreen/download/workspaces_and_data_sets.html}},
  url          = {https://www.uni-muenster.de/Voreen/download/workspaces_and_data_sets.html},
  note         = {Accessed November 20, 2026}
}

@misc{stanford_volume_archive,
  author       = {Marc Levoy},
  title        = {The Stanford Volume Data Archive},
  howpublished = {\url{https://graphics.stanford.edu/data/voldata/}},
  url          = {https://graphics.stanford.edu/data/voldata/},
  note         = {Accessed November 20, 2026}
}

@misc{lanl-cloverleaf,
  title        = {{Cloverleaf Data Artifacts for ArtIMis LDRD Dataset Overview}},
  author       = {Biswas, Ayan and Turton, Terece},
  howpublished = {Oceans 11 Data Repository, Los Alamos National Laboratory. \url{https://oceans11.lanl.gov/cloverleaf/}},
  url          = {https://oceans11.lanl.gov/cloverleaf/}
}

@misc{lanl-monopoly,
  title        = {{Monopoly Dataset Overview}},
  author       = {Chakrabarti, Sharmistha and Debardeleben, Nathan},
  howpublished = {Oceans 11 Data Repository, Los Alamos National Laboratory. \url{https://oceans11.lanl.gov/monopoly/}},
  url          = {https://oceans11.lanl.gov/monopoly/}
}

@misc{lanl-gray-scott,
  title        = {{DATASET: Gray-Scott reaction-diffusion}},
  author       = {DeBardeleben, Nathan},
  howpublished = {Oceans 11 Data Repository, Los Alamos National Laboratory. \url{https://oceans11.lanl.gov/grayScottSimulation/}},
  url          = {https://oceans11.lanl.gov/grayScottSimulation/}
}

@misc{lanl-electrostatics,
  title        = {{DATASET: Poisson's Equations for Electrostatics}},
  author       = {DeBardeleben, Nathan},
  year         = {2025},
  howpublished = {Oceans 11 Data Repository, Los Alamos National Laboratory. \url{https://oceans11.lanl.gov/electrostaticEquations/}},
  url          = {https://oceans11.lanl.gov/electrostaticEquations/}
}

@misc{lanl-heat-equations,
  title        = {{DATASET: Heat equations}},
  author       = {DeBardeleben, Nathan},
  howpublished = {Oceans 11 Data Repository, Los Alamos National Laboratory. \url{https://oceans11.lanl.gov/heatEquations/}},
  url          = {https://oceans11.lanl.gov/heatEquations/}
}

@misc{lanl-heat,
  title        = {{The High Explosives \& Affected Targets (HEAT) Dataset}},
  author       = {Banesh, Divya and Chakrabarti, Sharmistha and De, Soumi and Egozi, Gal Erez and Hickmann, Kyle Scott and Hlavacek, William Scott and Kaiser, Bryan Edward and Pandit, Sourabh and Pulido, Jr., Jesus and Schodt, David James and Sweeney, Christine Marie},
  year         = {2025},
  howpublished = {Oceans 11 Data Repository, Los Alamos National Laboratory. \url{https://oceans11.lanl.gov/heat/}},
  url          = {https://oceans11.lanl.gov/heat/}
}

@misc{lanl-bowtie-round-3,
  title        = {{Bowtie Manufacturing Images, Round 3}},
  author       = {Jones, Jr., William M. and Chakrabarti, Sharmistha and DeBardeleben, Nathan A.},
  howpublished = {Oceans 11 Data Repository, Los Alamos National Laboratory. \url{https://oceans11.lanl.gov/bowtie_3/}},
  url          = {https://oceans11.lanl.gov/bowtie_3/}
}

@misc{lanl-bowtie-rounds-1-2,
  title        = {{Bowtie Manufacturing Images, Round 1\&2}},
  author       = {Jones, Jr., William M. and DeBardeleben, Nathan A.},
  howpublished = {Oceans 11 Data Repository, Los Alamos National Laboratory. \url{https://oceans11.lanl.gov/bowtie_1_2/}},
  url          = {https://oceans11.lanl.gov/bowtie_1_2/}
}

@misc{lanl-asteroid-impact,
  title        = {{Asteroid Impact}},
  author       = {Patchett, John M. and Gisler, Galen Ross},
  year         = {2018},
  howpublished = {Oceans 11 Data Repository, Los Alamos National Laboratory. \url{https://oceans11.lanl.gov/deepwaterimpact/}},
  url          = {https://oceans11.lanl.gov/deepwaterimpact/}
}

@misc{lanl-nif,
  title        = {{NIF}},
  author       = {Sauppe, Joshua Paul},
  howpublished = {Oceans 11 Data Repository, Los Alamos National Laboratory. \url{https://oceans11.lanl.gov/nif/}},
  url          = {https://oceans11.lanl.gov/nif/}
}

@misc{banesh_firetec,
  author       = {Banesh, Divya and Linn, Rodman and Patchett, John},
  title        = {{FireTec} Dataset},
  howpublished = {\url{http://oceans11.lanl.gov/firetec/}},
  url          = {http://oceans11.lanl.gov/firetec/},
  note         = {Wildfire simulations used for the IEEE SciVis 2022 Contest}
}

@misc{lanl_oceans11,
  author       = {{Los Alamos National Laboratory}},
  title        = {{Oceans 11 Data Repository}},
  howpublished = {\url{https://oceans11.lanl.gov/}},
  url          = {https://oceans11.lanl.gov/},
  note         = {Accessed November 20, 2026}
}

\end{document}